# Is there a topological signature of spontaneous thought in sleep? A pre-registered test on pre-awakening EEG and dream reports

**Jayabrata Bhaduri**

CapaCloud Corp, Sheridan, Wyoming, USA

Corresponding author: Jayabrata Bhaduri, CapaCloud Corp, Sheridan, Wyoming, USA. Email: ceo@capa.cloud

---

## Abstract

Dreaming is the most extended form of spontaneous thought, but it is accessible only through reports given after waking. Objective markers of whether a sleeper was experiencing anything would open it to neuroscience. Because spontaneous thought is increasingly characterised by its dynamics, we asked whether the shape of the brain's short-timescale dynamics, rather than its spectral power, carries such a marker. In a pre-registered analysis of five laboratory datasets from a public dream database (1,421 awakenings, 167 participants), we reconstructed the state space of the final 30 seconds of electroencephalography before each awakening and measured its loop structure with persistent homology. In all five datasets and 141 unseen participants, the recordings contained more loop structure than linear surrogates with matched spectra, and a null control on linear input was clean. In non-rapid-eye-movement sleep, topological features alone distinguished awakenings followed by reports of experience from those followed by reports of no experience, above chance but modestly (area under the curve 0.58; adjusted interval 0.53 to 0.63). They added no detectable information to spectral features, and no classifier transferred between laboratories. In rapid-eye-movement sleep only one dataset was eligible, and the test was uninformative. The sleeping brain's dynamics thus have nonlinear geometric structure that tracks the presence of spontaneous mentation in non-rapid-eye-movement sleep, but on present evidence it is not a signature distinct from known spectral correlates of dreaming. We discuss implications for neural markers of spontaneous thought and a blinding procedure for testing them on public report data.

**Keywords:** dreaming; spontaneous thought; consciousness; sleep; EEG; topological data analysis; persistent homology; pre-registration

---

## Introduction

### Dreaming as spontaneous thought

A large part of conscious life is spontaneous. Experience-sampling estimates put mind-wandering at almost half of waking moments (Killingsworth & Gilbert, 2010), and much of sleep is filled with mentation that nobody chooses or directs. The dynamic framework of Christoff et al. (2016) places mind-wandering, creative thinking and dreaming on one continuum, defined by how freely thoughts arise and move rather than by what they contain. Within it, dreaming sits at the far, least constrained end.

Content and neuroimaging comparisons support the link between dreaming and waking mind-wandering. Dreams and mind-wandering share loose, audiovisual, emotional narratives. They engage overlapping default-network regions. In dreaming, prefrontal control regions are quieter still (Fox et al., 2013; Domhoff & Fox, 2015). Dreaming is therefore a natural test case for one of the central questions about spontaneous thought: can we find a neural signature of spontaneous thought?

## The access problem

Dreaming shares with all spontaneous thought a basic methodological problem: it is private. We know a sleeper was dreaming only from what they say after we wake them. Even that report is ambiguous:

- A sleeper may have had an experience and forgotten it.
- The "mind" may have gone blank, a state that has its own waking analogue in mind-blanking (Ward & Wegner, 2013; Andrillon et al., 2019).

A neural marker that predicted, before waking, whether a report of experience would follow would let us study the presence of spontaneous mentation without relying wholly on report.

Work on this question has mostly used spectral measures. In high-density EEG, reports of dreaming in both non-rapid-eye-movement (NREM) and rapid-eye-movement (REM) sleep were associated with reduced low-frequency activity over a posterior cortical "hot zone" (Siclari et al., 2017). Within NREM sleep, dream reports followed periods of less slow-wave power and more fast activity (Zhang & Wamsley, 2019).

The DREAM database (Wong et al., 2025) now pools awakenings and reports from many laboratories in a standardised form. Its first benchmarks show that spectral and time-series features predict reports of experience above chance but modestly. The reported area under the receiver operating characteristic curve (AUC) was 0.586 for NREM power spectra and 0.700 for REM features.

## Dynamics, geometry and topology

If spontaneous thought is defined by its dynamics, its neural correlates might show up more clearly in measures of the brain's dynamics than in its average power. One way to measure dynamics without a model is to reconstruct a signal's state space by time-delay embedding and to describe the shape of the resulting point cloud.

Persistent homology does this by counting topological features across a range of scales: connected components, loops ($\beta 1$) and enclosed voids ($\beta 2$). Loops in a delay embedding correspond to recurrent, oscillation-like trajectories. Changes in their number or persistence reflect changes in how the system revisits regions of its state space. These are properties that the power spectrum describes only partly.

This idea was proposed for dream EEG in an earlier preprint by our group (Takahashi, Yusuf & Bhaduri, 2026). That preprint projected high discrimination but analysed no data. Topological features of short, filtered EEG windows are easy to compute but hard to interpret. They might simply re-encode the signal's spectrum, and on noisy data the method itself can manufacture differences.

### This study

We therefore tested the idea as a pre-registered analysis of existing data. The design includes two safeguards that we believe are useful for any search for neural markers of private experience in pooled report data:

1. **A structural test (H0)** asks whether the EEG has loop structure beyond what its linear properties produce. It compares the EEG with surrogates that preserve its spectra and cross-spectra, and it adds a null control showing that the method does not separate linear data from their surrogates.
2. **A blinding procedure.** Every analysis of the signals was done openly and logged, while the reports themselves stayed sealed until the registration was public.

We then asked three registered questions:

- **H1 and H2:** do topological features alone predict reports of experience in REM sleep (H1) and in NREM sleep (H2)?
- **H3a and H3b:** do they add to spectral features (H3a in REM, H3b in NREM)?

---

## Methods and Materials

The registered protocol (Zenodo, doi:10.5281/zenodo.24446416, version 1, 23 November 2026) holds the complete specification. The analysis code was frozen at registration as git tag `registration-v1` and is archived in that record. The code used for this paper is released as doi:10.5281/zenodo.24468623. Its analysis code is identical to the registered code.

### Data

We used the DREAM database, registry version 10 (Wong et al., 2025; doi:10.26180/22133105; CC BY 4.0). We included five of the six datasets that Wong et al. selected for EEG analysis:

- Zhang & Wamsley (Zhang & Wamsley, 2019);
- Oudiette N1 (Lacaux et al., 2021);
- REM_Turku (Sikka et al., 2019);
- Multiple awakenings (Scarpelli et al., 2020);
- Tononi serial awakenings (Siclari et al., 2017).

Together they hold 1,429 records from 167 participants. All are secondary data collected with the original studies' ethical approvals.

The sixth dataset, Young adults, was excluded before any report was read (see "Pilot work and disclosures").

**Grouping by stage.** Awakenings were grouped by the sleep stage of the final epoch:

- **REM:** awakenings in Zhang, REM_Turku and Multiple awakenings.
- **NREM** (N1 to N3): awakenings in Zhang, Oudiette, Multiple awakenings and Tononi.

Awakenings from wakefulness were excluded from H1 to H3 and kept in H0, which uses no reports.

**Outcome.** The outcome was the DREAM database's primary contrast: *Experience* (1) versus *No experience* (0). Two categories were excluded as prespecified:

- *Experience without recall*, 59 confirmatory awakenings. The sleeper reports having experienced something but cannot recall its content.
- The combined category *No experience or without recall*, 20 awakenings.

### Preprocessing

Each awakening was processed as follows:

1. Take the final 30 s of EEG before awakening.
2. Filter with a zero-phase fourth-order Butterworth band-pass, 0.5 to 45 Hz, and a 50 Hz notch.
3. Resample to 128 Hz.
4. Robust z-score each channel.
5. Drop flat channels.

The montage was Fp1, C3 and O1, the only channels present in every dataset. In the Tononi dataset these are the nearest HydroCel-256 electrodes.

Nine records were excluded:

- the eight awakenings of one Tononi participant, whose Fp1 and C3 were flat throughout;
- one REM_Turku record with no file.

This left 1,421 awakenings.

### Topological features (Model T)

**Embedding.** Each epoch was cut into 5 s windows with a 1 s stride. Each window was embedded with dimension 7 per channel, 21 dimensions in total. The delay was fixed per dataset at the first autocorrelation zero-crossing (22 to 31 samples). Each window was reduced to at most 500 points by farthest-point sampling.

**Persistent homology.** We computed Vietoris–Rips persistent homology up to dimension 2 with Ripser (Bauer, 2021; Tralie et al., 2018).

**Features (244 in total).**

- Summary statistics over windows (mean, standard deviation, minimum, maximum and linear slope) of $\beta1$ and $\beta2$ at a filtration scale $\varepsilon^*$. The scale was chosen within each training fold from four candidate percentiles of pairwise distance.
- Persistence landscapes for loops and voids (Bubenik, 2015).
- Persistent entropy and total persistence.

### Spectral features (Model S) and the combined model (Model S+T)

Model S reimplements the DREAM benchmark's best feature sets on the common montage. It has 414 features:

- relative power in six frequency bands;
- the catch22 time-series features (Lubba et al., 2019), computed on each band-filtered signal.

The benchmark used F4, C4 and O2, which are absent from one dataset, so Model S is a reimplementation on different channels.

Model S+T concatenates both feature sets. In NREM models, sleep stage entered as a covariate.

### Classification and inference (H1 to H3)

**Classifier and tuning.** We used class-weighted gradient-boosted trees (XGBoost; Chen & Guestrin, 2016). They were tuned by Bayesian optimisation (Optuna; Akiba et al., 2019) over 100 trials, scored by inner five-fold cross-validated AUC grouped by participant. Models T, S and S+T went through the same procedure.

**Primary analysis.** Within each dataset, we ran stratified five-fold cross-validation grouped by participant. We repeated it ten times with different seeds and averaged the out-of-fold predictions. This gives one AUC per dataset. The test statistic is the unweighted mean across datasets (macro AUC).

**Eligibility.** A dataset entered a hypothesis only if it had at least ten awakenings of each class.

**Intervals.** Confidence intervals came from a two-level bootstrap with 2,000 resamples: participants were resampled within each dataset, with predictions held fixed. Intervals were Bonferroni-adjusted over the four tests to 98.75%.

**Decision rules.**

- H1 and H2 are supported if the lower bound exceeds 0.5.
- H3a and H3b are supported if the lower bound of the S+T minus S difference exceeds 0.

**Secondary analysis.** As a descriptive test of cross-laboratory generalisation, we trained on all but one dataset and tested on the remaining one (leave-one-dataset-out).

### Structural test (H0)

**Sample.** H0 used only participants not used in the pilot and excluded every file the pilot had analysed: 1,104 awakenings from 141 participants, all stages, with no reports used.

**Procedure.**

1. Divide each epoch into six non-overlapping 5 s windows.
2. For each window, compute $\beta1$ at the 10th percentile of pairwise distances. Do the same for one multivariate iterative amplitude-adjusted Fourier transform surrogate of that window (Schreiber & Schmitz, 1996, 2000). These surrogates preserve each channel's amplitude distribution and power spectrum, as well as the cross-spectra between channels.
3. Average the real-minus-surrogate difference per awakening, then per participant.

**Null control.** We repeated the procedure on a whole-epoch surrogate, which is linear by construction.

**Decision rule.** A dataset passes if:

- a one-sided Wilcoxon signed-rank test across participants gives $p < 0.05$; and
- the control's two-sided p is at least 0.05.

H0 is supported if at least three of five datasets pass.

## Blinding

**Label gate.** The data loader removed the report column at read time. Reports could be read only through a gate that logs every access. The gate opens confirmatory reports only when a registration identifier is present, in a configuration file added after the frozen code.

**Sealed slice.** Before any report was read, 15% of participants per dataset were sealed by a salted hash, and the list was committed with its checksum. This gave 25 participants and 189 awakenings, which never enter the confirmatory analysis.

**Report accesses.** The access log records exactly two:

- the sealed slice, before registration, to check the code end to end;
- the confirmatory set, once, after registration.

## Pilot work and disclosures

Before registration we analysed the signals, file headers, sleep stages and metadata openly, without reports. Every step is logged with its plan hashed before it was run. The pilot changed the study in four ways.

1. **H0 is post hoc in origin.** A prespecified surrogate test passed in all datasets. A null control added afterwards showed that some topological summaries (bar counts and entropy) separate linear data from their surrogates. Mean β1 was not affected, and it became H0. The null control is part of the registered H0.
2. **The Young adults dataset was excluded** before any report was read, for two reasons: - the null control fails there (AUC 0.73); - 3 of its 65 files are corrupt.

The decision was taken after topological results on that dataset had been seen. 3. **The sealed slice was used once as a code check.** Only one dataset, with three participants, was eligible, so its numbers carry no evidential weight. The protocol was not changed. 4. **A simulation-based power analysis** used the real participant structure and simulated reports. It found: - H1 needs a per-dataset AUC of about 0.65 to 0.70 for 80% power; - H2 needs about 0.60 to 0.65; - H3a is underpowered, with 37 to 54% power at a gain of 0.10; - H3b has 80% power at a gain of 0.10.

With no effect, the bootstrap's false-positive rate was 0.01 to 0.02 per test, against a nominal 0.006. This was disclosed before registration and not corrected.

## Deviations from the registration

The confirmatory analyses (H0 to H3) were run as registered, with no changes to code, settings, criteria or data. Some registered items are not reported in this paper:

- **Descriptive metrics** (balanced accuracy, Cohen's κ, F1, Matthews correlation) and per-dataset AUCs. The frozen script saved only the macro estimates.
- **The all-channel analysis.**
- **Exploratory analyses:** embedding-dimension and stride sweeps, wake-final descriptives, and content associations.

The pipeline is fully seeded, so these can be added without changing the predictions. If they are added, they will be labelled descriptive or exploratory.

---

# Results

## Sample and eligibility

The confirmatory read covered 1,241 awakenings. The eligibility rule restricted the classification tests considerably, as Table 1 shows:

- **REM:** only the Multiple awakenings dataset had at least ten awakenings of each class.
- **NREM:** three datasets were eligible.

**Table 1.** Confirmatory awakenings and eligibility (at least ten of each class).

| Stage | Dataset | Awakenings | Participants | Eligible |
| --- | --- | --- | --- | --- |
| REM | Zhang | 22 | 17 | no |
| REM | REM_Turku | 108 | 15 | no |
| REM | Multiple awakenings | 137 | 16 | yes |
| NREM | Zhang | 170 | 23 | yes |
| NREM | Oudiette | 24 | 18 | no |
| NREM | Multiple awakenings | 239 | 16 | yes |
| NREM | Tononi | 196 | 32 | yes |

## The sleeping EEG has loop structure beyond its linear properties (H0)

H0 was supported in all five datasets, where three were needed (Table 2). Across awakenings, mean β1 was 7.91 in the EEG and 5.88 in its surrogates. The effect was large at participant level, with standardised effects of 1.1 to 2.0. Every null control was clean.

**Table 2.** H0 by dataset (unit: participant).

| Dataset | Participants | Awakenings | Median real – surrogate β1 | One-sided p | dz | Control p | Result |
| --- | --- | --- | --- | --- | --- | --- | --- |
| Zhang | 24 | 245 | +2.26 | $1.2 \times 10^{-7}$ | 1.54 | 0.36 | pass |
| Oudiette | 54 | 183 | +2.71 | $3.3 \times 10^{-9}$ | 1.13 | 0.42 | pass |
| REM_Turku | 15 | 92 | +1.78 | $6.1 \times 10^{-5}$ | 1.56 | 0.76 | pass |
| Multiple awakenings | 16 | 370 | +0.84 | $7.6 \times 10^{-5}$ | 1.14 | 0.25 | pass |
| Tononi | 32 | 214 | +2.30 | $4.0 \times 10^{-7}$ | 2.03 | 0.27 | pass |

## Topology tracks NREM mentation, but no better than spectra (H1 to H3)

Table 3 gives the confirmatory results and Table 4 the descriptive results for all three models.

**Table 3.** Confirmatory tests (98.75% intervals, two-level participant bootstrap).

| Hypothesis | Statistic | Estimate | 98.75% interval | Result |
| --- | --- | --- | --- | --- |
| H1 (REM; 1 dataset) | Model T macro AUC | 0.432 | 0.267 to 0.558 | not supported |
| H2 (NREM; 3 datasets) | Model T macro AUC | 0.580 | 0.526 to 0.633 | **supported** |
| H3a (REM) | S+T − S | −0.065 | −0.121 to −0.010 | not supported |
| H3b (NREM) | S+T − S | +0.013 | −0.013 to +0.043 | not supported |

**Table 4.** Descriptive macro AUCs (same bootstrap, 98.75% intervals).

| Stage | Model T | Model S | Model S+T |
| --- | --- | --- | --- |
| REM | 0.43 (0.27–0.56) | 0.62 (0.47–0.73) | 0.55 (0.44–0.65) |
| NREM | 0.58 (0.53–0.63) | 0.61 (0.54–0.68) | 0.63 (0.56–0.69) |

**NREM sleep.** The topological model distinguished awakenings followed by reports of experience from those followed by reports of no experience, above chance, so H2 is supported. It was not better than the spectral model (T minus S = −0.033, interval −0.109 to 0.044). Adding topology to spectral features did not improve discrimination detectably, so H3b is not supported.

**REM sleep.** The test rests on one dataset of 16 participants. The topological model scored below chance. Adding topology to spectral features lowered the AUC by 0.065, and the interval excludes zero. This is a descriptive observation. H3a was registered as underpowered, and harm was not a registered hypothesis.

### Nothing transfers across laboratories

Table 5 shows that NREM models trained on two datasets and tested on the third were at or near chance:

- the topological model scored 0.47 to 0.50;
- the spectral model scored 0.40 to 0.60.

REM transfer could not be assessed with one eligible dataset.

**Table 5.** NREM leave-one-dataset-out AUC (descriptive).

| Held-out dataset | Model T | Model S | Model S+T |
| --- | --- | --- | --- |
| Zhang | 0.47 | 0.60 | 0.57 |
| Multiple awakenings | 0.50 | 0.40 | 0.39 |
| Tononi | 0.50 | 0.53 | 0.50 |

---

## Discussion

### A geometric property of sleep dynamics that linear models miss

Within 5 s windows, the sleeping brain's EEG traces trajectories with more persistent loops than linear processes with the same spectra and cross-spectra. This holds in five laboratories and in participants the pilot never touched. The method produces no such difference on linear input.

We read this as evidence that short-timescale EEG dynamics have a nonlinear recurrent organisation that power spectra do not capture. This is a precondition for topological descriptions of the brain's dynamics to tell us anything new. It is not, by itself, evidence that this organisation bears on experience.

### A marker of whether, not of how

The topological features carried a small signal about NREM experience. Within a laboratory, they predicted above chance whether a sleeper woken from NREM sleep would report having experienced something. Three qualifications limit what this means for the search for a signature of spontaneous thought.

1. **The signal is weak and close to the boundary.** Its lower bound was 0.53, and the bootstrap was, by our own simulations, somewhat liberal at these participant counts.
2. **It is not distinct from spectra.** The topological model did no better than the spectral model, and combining them added nothing detectable. The most economical reading is that topology captures, in a different coordinate system, the same shift in NREM activity that spectral studies have linked to dreaming: less slow activity and more fast activity, particularly over posterior cortex (Siclari et al., 2017; Zhang & Wamsley, 2019). Our montage includes an occipital channel, but with three electrodes we cannot localise the effect.
3. **It does not travel.** Models trained in some laboratories failed in another. This held for spectral and topological features alike.

The DREAM datasets differ in awakening protocol, interview and report coding as well as hardware. The relation between EEG and report may therefore be partly specific to how each laboratory elicits and classifies reports. For research on spontaneous thought, this is a reminder that a "neural signature" is defined against a report procedure. A signature found within one procedure may not be a property of the experience itself.

### Waking and dreaming forms of spontaneous thought

A central question is how waking and dreaming spontaneous thought relate. Our data bear on this only indirectly. The marker we tested indexes the presence of reported mentation, not its dynamics: we measured the geometry of brain dynamics, not the flow of thought.

The dynamic framework (Christoff et al., 2016) predicts that dreaming, as the least constrained form of spontaneous thought, should differ from directed states in how thoughts move rather than whether they occur. Testing that prediction would require reports that describe transitions, which DREAM's binary contrast does not provide.

The same EEG pipeline could, however, be applied to waking rest with experience sampling, where mind-wandering and mind-blanking reports are available (Ward & Wegner, 2013; Andrillon et al., 2019). Our H0 result would then predict loop structure beyond linear surrogates in waking EEG as well. The open question is whether its variation distinguishes mind-wandering from blank or externally focused states better than spectral power does.

### Methodological lessons for studying private experience in pooled data

Two features of the design may be useful beyond this study:

- **Surrogate tests need a null control.** Without one, our pilot would have accepted a test that passed partly through an artefact of the method.
- **A logged label gate makes pilot work on public report data compatible with confirmatory testing.** Signals can be explored openly while reports stay sealed until a registration is public.

Open report databases make it easy to analyse reports before deciding what to test. Separating these steps by mechanism rather than by intention is one way to keep searches for neural markers of private experience honest.

### Limitations

- The common montage has only three left-hemisphere electrodes.
- Only the final 30 s before awakening was used.
- The REM test rests on one dataset, so REM is effectively untested.
- Per-dataset estimates within the NREM macro average are not yet reported, so we cannot say whether H2 is carried by one dataset.
- The binary report contrast cannot distinguish forgotten experience from absent experience.
- As in all secondary analyses, the author knew the published benchmarks before analysing the data.

## Conclusions

Persistent homology detects nonlinear loop structure in the sleeping EEG that linear surrogates do not reproduce. Within a laboratory, that structure weakly predicts whether a person woken from NREM sleep reports a spontaneous experience. However, it adds nothing detectable to spectral measures and does not generalise across laboratories. A topological signature of spontaneous thought in sleep, distinct from known spectral correlates, is not supported by these data. Finding one will probably require richer reports of how mentation unfolds, not just whether it occurred.

---

## Acknowledgements

We thank the investigators who contributed their recordings and reports to the DREAM database.

AI disclosure: Claude Code (Anthropic; Claude Opus 5.5 model) was used to help write the analysis code, documentation and manuscript text, under the author's direction. The author designed the study, reviewed and verified all AI-assisted output, and takes full responsibility for the content. The AI tool is not an author.

## Author contributions (CRediT)

Jayabrata Bhaduri: Conceptualization, Methodology, Software, Formal analysis, Investigation, Data curation, Writing – original draft, Writing – review & editing, Visualization, Project administration.

## Conflict of interest

Jayabrata Bhaduri is employed by CapaCloud Corp. The author declares no other competing interests.

## Funding

This research received no funding.

## Data availability

The EEG recordings and reports are available from the DREAM database (doi:10.26180/22133105, CC BY 4.0) and are not redistributed. The registered protocol and the code frozen at registration are archived at doi:10.5281/zenodo.24446416. The analysis code (version 1.0.0, MIT licence) is archived at doi:10.5281/zenodo.24468623. It includes the pilot log, the power analysis and the results documents.

## Open science

The study was pre-registered with an analysis plan (doi:10.5281/zenodo.24446416). The data are openly available from the DREAM database and the analysis code from Zenodo. An earlier, data-free version of the proposal is available as a preprint (arXiv:2607.09662).

---